\documentclass[journal,letterpaper]{IEEEtran}
\IEEEoverridecommandlockouts

\usepackage[noadjust]{cite}
\usepackage{amsmath,amssymb,amsfonts}
\usepackage{graphicx}
\usepackage{dcolumn}
\usepackage{bm}
\usepackage{xcolor} 
\usepackage{braket}

\usepackage[T1]{fontenc}

\usepackage{upgreek}

\usepackage{placeins}
\usepackage{braket}

\newcommand{\parens}[1]{\left({#1}\right)}
\newcommand{\eqr}[1]{Eq.~(\ref{#1})}
\newcommand{\figr}[1]{Fig.~\ref{#1}}
\newcommand{\tr}[1]{\mathbf{Tr}\parens{#1}}
\newcommand{\registeredmark}{\textsuperscript{\tiny\textregistered}}

\begin{document}

\title{Compact Models of Charge and Spin Qubits for Quantum Computing and Hybrid Quantum-Classical Microwave Circuit Simulations}

\author{\IEEEauthorblockN{Lorenzo Peri}~(lorenzo@quantummotion.tech)\\
\IEEEauthorblockA{\textit{Quantum Motion}, London, United Kingdom}\\
\and
\vspace{1em}
\IEEEauthorblockN{Alberto Gomez-Saiz}~(alberto@quantummotion.tech)\\
\IEEEauthorblockA{\textit{Quantum Motion}, London, United Kingdom\\
\textit{Dept. Electrical and Electronic Engineering}, Imperial College London, United Kingdom}\\
\and
\vspace{1em}
\IEEEauthorblockN{M. Fernando Gonzalez-Zalba}~(fernando@quantummotion.tech)\\
\IEEEauthorblockA{\textit{Quantum Motion}, London, United Kingdom \\
\textit{CIC nanoGUNE BRTA}, Donostia-San Sebastian, Spain\\
\textit{IKERBASQUE}, Basque Foundation for Science, Bilbao, Spain}
\thanks{M.F.G.-Z. acknowledges support from the European Union under the European Research Council (ERC) Consolidator Grant agreement No. 101230992 and the UKRI Future Leaders Fellowship (MR/V023284/1). 
A.G.-S. acknowledges an Industrial Fellowship from the Royal Commission for the Exhibition of 1851.}
}

\IEEEaftertitletext{%
  \vspace{-3\baselineskip}%
  \begin{center}%
    \fbox{%
        \parbox{\textwidth}{%
            This work has been submitted to the IEEE for possible publication.
            Copyright may be transferred without notice, after which this version
            may no longer be accessible.
        }%
    }%
  \end{center}%
  \vspace{1\baselineskip}%
}

\maketitle

\begin{abstract}
    Scalable solid-state quantum computation demands integration of quantum systems with digital and analog electronics. This needs to be achieved at deep-cryogenic temperatures ($\leq$10~K) and within constrained power and noise budgets to protect the quantum information from decoherence. Leveraging quantum phenomena may help alleviate such challenges, enabling ultra-low-power hybrid quantum-classical microwave circuits for qubit control and readout. 
    We present novel compact modeling of quantum systems that recasts the quantum dynamics into coupled differential equations compatible with the standard modified nodal analysis used by electrical circuit simulators, and present the implementation of qubit models in Verilog-A demonstrating accurate representation of coherent quantum phenomena.
    We further introduce quantum-state-resolved small-signal analyses, and use them to compare dispersive and resonant readout of a charge qubit, finding good agreement with the analytical theory of circuit quantum electrodynamics. Finally, we show that quantum coherence enhances the power output of a charge-qubit frequency tripler by more than two orders of magnitude, and identify the resonant mechanism responsible.
    This work paves the way for the use of standard EDA tools in the field of quantum technologies to simulate the behavior of pure quantum and quantum-classical hybrid circuits.
\end{abstract}

\begin{IEEEkeywords}
Compact Modeling, Hybrid Circuits, Quantum Technologies, Quantum Computing, Quantum Dots, Dispersive Readout, Spin Qubits.
\end{IEEEkeywords}

\section{Introduction}

\bstctlcite{IEEEexample:BSTcontrol}
Quantum computation is rapidly advancing towards application-scale~\cite{zhong2020quantum}. However, the large number of qubits required poses challenges at the quantum-classical interface, where analog and digital electronics must integrate with the quantum layer at cryogenic temperatures ($\leq$10~K) and operate within the tight accuracy, noise, thermal, and power budgets necessary for reliable, scalable quantum information processing~\cite{Bartee_2025,Reilly2015,Pauka_2021,vanDijk_2019}.
Compact modeling of quantum devices is a critical step for quantum technologies to leverage the many decades of electronic computer-aided design and automation tools in the semiconductor industry~\cite{sangiovanni-vincentelli_corsi_2010}, enabling quantum and integrated circuit engineers to co-simulate the quantum-classical systems capable of performing error-corrected quantum computations~\cite{Gonzalez-Zalba_2021}.
The highly nonlinear analog nature of the quantum dynamics \cite{Peri_2025} necessitates accurate simulation tools that meet the stringent requirements of quantum information processing \cite{vanDijk_2019}. 

In addition, this intrinsic nonlinearity has sparked a growing interest in co-integrating quantum elements with conventional devices in analog circuits, to realize low-power, low-noise, compact circuits for applications such as cryogenic sensors and microwave circuits~\cite{Cochrane_2022,Oakes_Peri_2023,Xu_2026,laine2025highfidelity,drayne2026}. Co-simulation allows detailed, quantitative understanding of the quantum-classical interface, enabling evaluation of the impact of back-action on key quantum information processing metrics such as gate or readout fidelities.
In this work, we discuss how the dynamics of quantum systems may be recast without approximation in a form compatible with classical modified nodal analysis, enabling the coexistence of \textit{classical} and \textit{quantum} networks within a single compact model, which may then be embedded in arbitrary circuits. To validate the capabilities of the modeling framework we present the implementation of charge and spin qubits as well as the integration of a charge qubit with a dispersive readout circuit.
In this extended work~\cite{Peri_ICMC_2026}, we further introduce state-resolved small-signal analyses, in which the qubit state is prescribed at the operating point, exploring the equivalent (instantaneous) admittance of each qubit state. We use these to compare dispersive and resonant readout of a charge qubit, and benchmark the simulated frequency shifts against the analytical theory of circuit quantum electrodynamics (cQED)~\cite{Blais_Grimsmo_Girvin_Wallraff_2021}. Finally, we analyze the time- and frequency-domain periodic steady state of a qubit-based frequency tripler, and highlight a resonant mechanism behind the enhancement of its output due to quantum coherence.
All simulations presented in this work have been performed using Cadence Spectre\registeredmark.

\section{Compact modeling of quantum systems}
\label{sec:theory}

It is best to think of quantum-classical co-simulation as an effort in describing two separate (but coupled) \textit{worlds} evolving according to different constitutive laws. 
The classical electronic circuit \textit{world} is represented by a nodal network, whose dynamics are described by Kirchhoff's current and voltage laws (KLs).
The \textit{quantum network}, meanwhile, represents the state of the quantum system.
Typically, the dynamics of \textit{isolated} quantum systems is modeled via the Schr\"odinger equation. However, the resulting time-evolution must be \textit{unitary} (and thus time-reversible), which prevents the quantum system from exchanging (\textit{leak}) energy and entropy with the classical world. Modeling these processes is essential to represent the behavior of quantum devices, as they are responsible for both decoherence of the quantum information, and dynamic dissipation~\cite{Peri_2024,Kitsenko_2026}.
The most widely used mathematical framework to include such effects is the Lindblad master equation (LME), upon which this work is based. The quantum state of the system is described via an $N\times N$ \textit{density matrix} $\rho$ (where $N$ is the number of quantum levels), whose entries represent the \textit{quantum nodes} of the model to be evolved by the simulator. 
The LME defines the quantum evolution as 
\begin{equation}
    \frac{d}{dt}\rho(t) = \mathcal{L} \rho(t) ,
    \label{eq:LME_def}
\end{equation}
\noindent
where $\mathcal{L}$ is the linear (super-)operator 
\begin{equation}
    \mathcal{L} \rho = -{\rm i} \left[H/\hbar, \rho\right] + \sum_l \Gamma_l \left(L_l\rho L_l^\dagger - \frac{1}{2}\left\{L_l^\dagger L_l , \rho \right\}\right),
    \label{eq:LME_expl}
\end{equation}
known as the \textit{Liouvillian} of the system, $H$ is the Hamiltonian of the quantum system, and $L_l$ are the \textit{jump} operators each describing a particular decoherence process (e.g., particle exchange, relaxation, or dephasing), occurring at rate $\Gamma_l$ (calculated, e.g., via Fermi's golden rule).
This formulation is entirely general, and describes the (Markovian) dynamics of arbitrary quantum systems. However, in this work we focus on systems based on quantum dots (QDs), which are particularly relevant because of their compatibility with CMOS processing and industrial fabrication \cite{laine2025highfidelity,clarke2025spinreadout22nm}.
Linearity of \eqr{eq:LME_def} allows us to describe the evolution of each element of $\rho$ as
\begin{equation}
    \frac{d}{dt} \rho_{i,j} = \sum_{k,l} \mathcal{L}_{klij} \rho_{k,l} 
    \Rightarrow
    \frac{d}{dt} \rho_{i,j} + \frac{\rho_{i,j}}{\tau_{i,j}} = \sum_{k,l \neq i,j} I^{\rho}_{k,l\rightarrow i,j} ,
    \label{eq:rho_VCCS}
\end{equation}
\noindent
equivalent to a parallel RC driven by ($N^2 -1$) voltage controlled current sources (VCCSs) whose values depend linearly on other elements of the density matrix.
We stress that, in general, both $\rho$ and $\mathcal{L}$ are \textit{complex} quantities, and thus \eqr{eq:rho_VCCS} represents an \textit{oscillating} node rather than an exponential decay. Moreover, care must be taken during implementation of the compact model to separate as necessary real and imaginary parts to comply with the need for \textit{real-valued} nodal voltages and currents expected by simulators. This possibility is guaranteed by the hermicity of $\rho$ and linearity of the LME.
Understanding how signals may cross the \textit{world boundaries} between quantum and classical nodes is then an application of Maxwell's equations and quantum electrodynamics. Charges in QD systems couple to the voltage applied to the device's terminals (e.g. gates and ohmic contacts) via the generated electric field, which defines the electrostatic potential where single electrons (or holes) are confined, determining the value of the Hamiltonian and jump operators in \eqr{eq:LME_expl}. In the presence of magnetic fields, one must also account for the system's spins via Zeeman interactions. 
Moreover, the model must enforce charge conservation \cite{McAndrew_2015}, ensuring that every charge entering or exiting the quantum \textit{world} is \textit{balanced} by classical charges sunk or sourced by the relevant terminal. In particular, this includes both charges flowing to and from ohmic contacts and changes in the screening charges in the capacitors coupling the quantum system and the terminals.
In QD systems, each site must have a discrete occupation dictated by the Coulomb blockade. The \textit{probability} of occupation of each site (and thus its charge) is a \textit{quantum} observable determined by $\rho$. 
Considering a QD array where the $l^{\rm th}$ gate is coupled to the $k^{\rm th}$ site via a capacitance $C_{k,l}$, at equilibrium, the respective screening charge will read
\begin{equation}
  Q_{k,l}/C_{k,l} = e P_k/C_{\Sigma_k} ,
\end{equation}
\noindent
where $C_{\Sigma_k}$ is the QD's total capacitance and $P_k=\tr{\Pi_k \rho}$ its probability of occupation \cite{Peri_2023}. 
Therefore---defining the lever arm $\alpha_{k,l} = C_{k,l}/C_{\Sigma_k}$---the screening current at each terminal arising from charge movements within the quantum system reads \cite{Peri_2023}
\begin{equation}
  I_{l}(t) = e\sum_k \alpha_{k,l} \dot{P}_k(t).
  \label{eq:rho_to_I}
\end{equation}
This current enters the model's terminal and thus must satisfy the global circuit's KLs.

\section{Quantum compact models}
\label{sec:models}

In this section we showcase the capability of our compact modeling framework to reproduce coherent quantum behavior. For simplicity, we focus the discussion on a double QD (DQD) system exchanging one electron between two sites. First, we neglect the spin degrees of freedom of the system, discussing its behavior as a charge qubit (CQ). We then discuss the spin behavior in an even transition, showcasing compact modeling of a singlet-triplet spin qubit (STQ).

\begin{figure}[tb]
    \centering
    \includegraphics[width=0.9\linewidth]{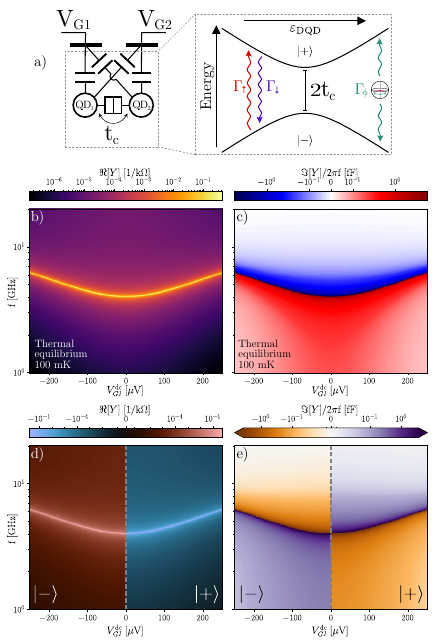}
    \caption{\textbf{Admittance of a double-quantum-dot charge qubit.}
    (a) Schematic of the CQ from an electrical (left) and quantum (right) perspective. Real (b) and imaginary (c) parts of the admittance seen by G1 of the CQ in thermal equilibrium at $T=100$\,mK varying dc bias and excitation frequency ($V_{\rm G2}=0$). Conductance (d) and reactance (e) of the ground ($\ket{-}$, left) and excited ($\ket{+}$, right) states. Only half of the detuning is shown per state thanks to symmetry.
    }
    \label{fig:DQD_Simple}
\end{figure}

\textit{\textbf{Charge qubit} --- }The first system we consider is a charge qubit, consisting of a DQD exchanging a single electron whose spin degree of freedom is neglected. The two QDs are electrostatically coupled to each other and to two gates (\figr{fig:DQD_Simple}a). A (charge) tunnel coupling $t_c$ models the quantum interaction arising from the wave-function overlap between the neighboring sites.
From a quantum-mechanical standpoint, this forms a prototypical two-level system (\figr{fig:DQD_Simple}a) described by the Hamiltonian \cite{Peri_2023}
\begin{equation}
    H = \frac{1}{2} \begin{pmatrix}
        -\varepsilon_{\rm DQD} & 2 t_{\rm c}\\
        2 t_{\rm c} & \varepsilon_{\rm DQD}\\
    \end{pmatrix}  ,
\end{equation}
\noindent where
$\varepsilon_{\rm DQD} /e = \alpha_{{\rm G}_1} V_{{\rm G}_1} - \alpha_{{\rm G}_2} V_{{\rm G}_2}$
is the DQD detuning. The presence of a finite tunnel coupling causes the system's eigenstates (ground $\ket{-}$ and excited $\ket{+}$) to become delocalized between the two sites near zero detuning, where the energy crossing is avoided.
The model also includes phonon-mediated charge relaxation ($\Gamma_\downarrow$) and excitation ($\Gamma_\uparrow$), as well as dephasing ($\Gamma_\phi$) in the Markovian approximation \cite{Peri_2023}, ensuring that the system reaches thermal equilibrium in its unperturbed steady state.
Figure~\ref{fig:DQD_Simple} shows the small-signal ac admittance seen by G1 for a CQ in thermal equilibrium with $2 t_c / h = 4$\,GHz and comparatively long coherence times ($T_1 = 1/(\Gamma_\downarrow + \Gamma_\uparrow) = 15$\,$\mu$s, $T_\phi=1/\Gamma_\phi=10$\,ns, $T = 100$\,mK) as a function of dc detuning and excitation frequency.
For low frequencies ($f \ll 2 t_c /h$), the response of the system is mostly reactive. In particular, \figr{fig:DQD_Simple}c shows a peak centered at zero detuning, which is known as the \textit{quantum capacitance}, proportional to the second derivative of the energy levels with respect to gate voltages \cite{Peri_2023}.
\begin{figure}[tb]
    \centering
    \includegraphics[width=0.89\linewidth]{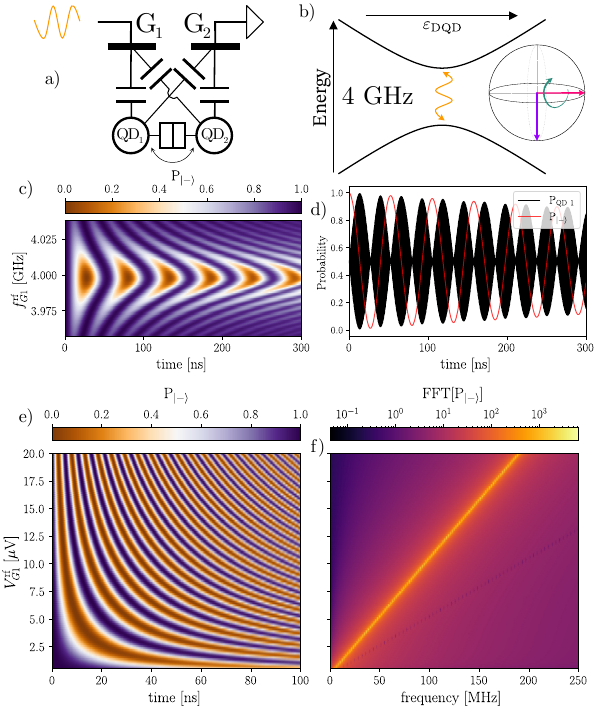}
    \caption{\textbf{Rabi oscillations of a charge qubit.}
    Circuit (a) and energy levels (b) of the driven qubit ($2 t_c = 4$\,GHz). (c) Rabi chevron at different excitation frequencies. (d) Ground state ($\ket{-}$) and charge occupation for on-resonance driving. (e-f) Rabi frequency as a function of excitation amplitude.
    }
    \label{fig:DQD_Rabi}
\end{figure}
In this regime, the dynamics is mostly adiabatic, with a finite conductance originating from dynamic Sisyphus processes with the phonon bath \cite{Peri_2024,Peri_2023}. 
A different behavior is observed when the CQ is excited near resonance. Most notably its reactance becomes negative for $f>\Delta E /h$ ($\Delta E = \sqrt{\varepsilon_{\rm DQD}^2 + 4 t_c^2}$ being the energy difference between $\ket{\pm}$).
This can be understood by recalling that the CQ may be modeled in the small-signal regime as an RLC oscillator \cite{Peri_2023}, whose response changes from capacitive to inductive if excited above resonance, with the system's dissipation peaking at resonance (\figr{fig:DQD_Simple}b).
Figure~\ref{fig:DQD_Simple} shows the conductance and reactance of the ground ($\ket{-}$) and excited ($\ket{+}$) states, which have opposite signs for the two states. The excited state has a \textit{negative} quantum capacitance at low frequencies, owing to the opposite curvature of its energy level (\figr{fig:DQD_Simple}a), as is characteristic of any reactance arising from an avoided crossing~\cite{Peri_2023,kuhn2026,Peri_vonHorstig_2024,von_Horstig_2025}. 
The negative quantum capacitance may be understood by considering that in the excited state charge moves \textit{against} the driving field. Hence, upon an adiabatic ac excitation, charge oscillates in \textit{antiphase} with the voltage.
The conductance of the excited state also changes sign. In particular, the Hamiltonian and Hermes terms become negative, while the (small) relaxation-driven Sisyphus term remains positive~\cite{Peri_2023,kuhn2026}. This may be understood once again by considering the charge movement to be in antiphase with the excitation. However, a simpler picture emerges by considering that there is energy stored in an inverted quantum system. 
In order to perform a small-signal ac analysis, the model is linearized around a fully populated excited state.
The state occupations are constrained to the desired value during operating-point calculation only (within an \texttt{analysis("static")} block), while the full master equation---including relaxation---is linearized in the ac analysis. This is the quantum density matrix equivalent of specifying the trapped flux in a loop of ideal inductors or the charge in a floating gate.
From a quantum perspective, this may be pictured as the instantaneous linear response in the limit of infinite $T_1$ (but finite dephasing) of the system. In spirit, this may be conceptualized as an effective pumping that instantaneously exactly balances relaxation, which is known to enable gain in inverted quantum systems~\cite{Stockklauser_2015,Liu_2015}.
Notably, the frozen-state limit is \textit{required} to properly define an equivalent small-signal admittance of a quantum system in any state that is not its equilibrium point~\cite{Peri_2023}. Formally, this describes the system before it relaxes, i.e., for timescales shorter than $T_1$.
In practice, this is not restrictive because interesting states for quantum information processing are typically long-lived compared to relevant manipulation and readout times. The difference in equivalent admittances of the CQ depending on its quantum state is at the core of dispersive readout of quantum systems, as discussed below.

It is particularly interesting for quantum information processing to correctly model transient behavior outside the (ac) steady state. From a thermodynamic perspective, quantum-information-carrying qubits are out-of-equilibrium systems in a low-entropy state, and we are typically interested in modeling how such information may be manipulated, as well as any decoherence effects introduced by back-action and couplings to external elements (e.g. control and readout circuitry).
To demonstrate the capabilities of our modeling to correctly reproduce coherent quantum behavior, we analyze a cornerstone of driven time-dependent quantum mechanics: Rabi oscillations (\figr{fig:DQD_Rabi}).
Gate~1 of the CQ is connected to a large-signal sinusoidal source, while G2 is grounded for simplicity. The system is initialized in the charge ground state ($\ket{-}$) at zero detuning, and its transient behavior analyzed.
Figure~\ref{fig:DQD_Rabi}c shows that, if the driving tone is resonant with the qubit frequency, the system's state can be coherently driven from the ground to the excited state, effectively performing an $\hat{x}$ gate in the CQ's Bloch sphere (\figr{fig:DQD_Rabi}b inset). The resulting pattern arising from sweeping the frequency around resonance is the well-known Rabi \textit{chevron}, oscillating at the Rabi frequency. It is important to recall that the Rabi frequency defines a \textit{rotating wave} followed by the system's state on the Bloch sphere. However, at the degeneracy point ($\varepsilon_{\rm DQD}=0$), the two eigenstates are delocalized between the two QDs. This leads to fast charge oscillations---much faster than the Rabi frequency---whose \textit{envelope} is defined by the chevron. Figure~\ref{fig:DQD_Rabi}d demonstrates the capability of the model to reproduce this behavior, also showing the exponential decay of the oscillations (and hence finite fidelity of the $\hat{x}$ rotation) introduced by the finite coherence time.
Another behavior expected from quantum mechanics is the linear dependence of the Rabi frequency on the excitation amplitude (\figr{fig:DQD_Rabi}e,f).

\begin{figure}[tb]
    \centering
    \includegraphics[width=0.9\linewidth]{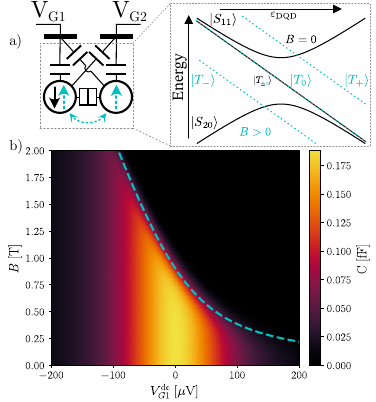}
    \caption{\textbf{Capacitance of a singlet-triplet spin qubit.}
    (a) Schematic of the STQ from an electrical (left) and quantum (right) perspective. (b) Low-frequency ($f=100$\,MHz$\ll2t_c=4$\,GHz) capacitance of G1 for varying magnetic field $B$, showing Pauli spin blockade.
    }
    \label{fig:ST_simple}
\end{figure}

\textit{\textbf{Singlet-triplet spin qubit} --- }We now broaden the model description to include spin physics. In particular, we model an even-parity transition ($(2,0)\leftrightarrow(1,1)$ charge occupations, see \figr{fig:ST_simple}a) because of its relevance to quantum technologies due to the phenomenon of Pauli spin blockade (PSB) \cite{laine2025highfidelity}. The Pauli exclusion principle states that the two-electron wave function must be completely antisymmetric; thus, in order to occupy the same QD level (symmetric charge degrees of freedom), two (spinful) electrons must be in an antisymmetric spin state. This spin state takes the name of a \textit{singlet} ($\ket{S_{20}}=\parens{\ket{\uparrow\downarrow}-\ket{\downarrow\uparrow}}/\sqrt{2}$) and is the only state allowed in the $(2,0)$ charge configuration \cite{Peri_vonHorstig_2024}.
When the two electrons occupy separate QDs, all four possible spin states are allowed: one singlet $\ket{S_{11}}$ and three triplets $\ket{T_-}=\ket{\downarrow\downarrow},\ket{T_0}=\parens{\ket{\uparrow\downarrow}+\ket{\downarrow\uparrow}}/\sqrt{2},\ket{T_+}=\ket{\uparrow\uparrow}$ (\figr{fig:ST_simple}a).
For modeling simplicity we neglect spin-orbit coupling \cite{Peri_vonHorstig_2024}, hence tunneling preserves spin orientation. Thus, only $\ket{S_{11}}$ may couple to the $\ket{S_{20}}$ state via $t_c$, while at zero magnetic field ($B=0$) the triplets are degenerate. Moreover, singlet states have zero total spin, hence their energies are not affected by the field, while for $B>0$ the three triplets split because of the Zeeman interaction (\figr{fig:ST_simple}b).
The Pauli exclusion principle mandates that, in the absence of relaxation, the $(1,1)\rightarrow(2,0)$ transition is allowed to occur only for the $\ket{S_{11}}$ state, while it is \textit{blockaded} for the triplet states. 
This is of great technological importance as it provides a mechanism of conversion between spin and charge degrees of freedom, and is at the core of fast high-fidelity readout in most spin qubit architectures \cite{laine2025highfidelity}.
The effect of PSB is shown in \figr{fig:ST_simple}, which reports the small-signal capacitance of the system in thermal equilibrium simulated via an ac analysis. 
As $B$ increases, the $\ket{T_-}$ state lowers its energy and progressively becomes the system's ground state. This singlet-triplet crossing occurs at $2 g \mu_{\rm B} B = \sqrt{(2 t_{\rm c})^2 + \varepsilon_{\rm DQD}^2} - \varepsilon_{\rm DQD}$, demarcated by the dashed hyperbola in \figr{fig:ST_simple}b.
As mentioned, when the system is in a triplet spin state, charge is completely localized and charge transitions between the QDs are forbidden by the exclusion principle.
Recalling Section~\ref{sec:theory}---or \figr{fig:DQD_Simple}---the electrical response of a quantum system directly depends on the ability of electric stimuli to alter the charge configuration. Consequently, the system's capacitance drops sharply to zero when the system is in the $\ket{T_-}$ state. This \textit{candlestick} shape is the traditional signature of PSB, demonstrating the ability of the compact model to include spin degrees of freedom.

\begin{figure}[tb]
    \centering
    \includegraphics[width=0.9\linewidth]{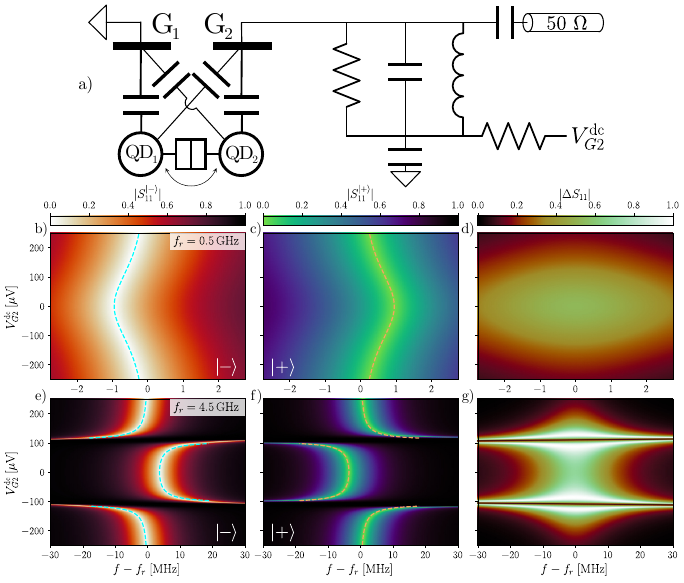}
    \caption{\textbf{Dispersive sensing of a charge qubit.}
    (a) CQ coupled to an RLC resonator. Reflection coefficient ($S_{11}$) in the dispersive ($f_r\ll 2 t_c / h$, panels b--d) and resonant ($f_r\sim \Delta E/h$, panels e--g) conditions. The CQ admittance (and thus the response of the hybrid circuit) differs if the system is in its ground ($\ket{-}$, panels b,e) or excited ($\ket{+}$, panels c,f) state. Panels d,g show the readout contrast $|\Delta S_{11}| = |S_{11}^{\ket{-}} - S_{11}^{\ket{+}}|$. In the dispersive limit (panel d) the small frequency shift compared to the resonator linewidth limits the change in reflection coefficient, which approaches $|\Delta S_{11}| = 1$ in the resonant regime. Values with $|S_{11}^{\ket{+}}|>1$ (and $|\Delta S_{11}| > 1$) are saturated at $1$ (see text).
    }
    \label{fig:DQD_Refl}
\end{figure}

\section{Hybrid quantum-classical circuits}

We now explore the potential for co-simulations of hybrid quantum-classical circuits enabled by our compact models.

\textit{\textbf{Dispersive sensing of a charge qubit} --- }To showcase the model's capability we study the circuit in \figr{fig:DQD_Refl} composed of the CQ in Section~\ref{sec:models} ($2t_c=4$\,GHz) connected to an RLC resonator, a dc bias tee, and coupled to a 50\,$\Omega$ transmission line via an access capacitor. We then explore the system's reflection coefficient $S_{11}$ varying the dc operating point and CQ state, calculated in the long-lived state limit discussed above. This is the typical circuit configuration employed for dispersive readout of QD systems \cite{Peri_vonHorstig_2024,von_Horstig_2025}.
Figure~\ref{fig:DQD_Refl}b--d show the S-parameter in the dispersive limit, where the RLC resonator is tuned such that $f_r\ll2t_c/h$.
As expected, the CQ's response in this regime is dominated by its quantum capacitance, which causes the resonant frequency to decrease at zero bias for the ground state, and to increase for the excited state. This provides the contrast shown in \figr{fig:DQD_Refl}d.
Figures~\ref{fig:DQD_Refl}e--g, conversely, present the system's response in the resonant limit. As expected from \figr{fig:DQD_Simple}, the CQ's ground-state response switches from capacitive to inductive when probed above $\Delta E/h$. This is reflected in a different sign of the frequency shift, which grows as $f_r$ approaches the qubit frequency. 
The CQ's reactance also changes sign between the two states (\figr{fig:DQD_Simple}e), inverting the frequency shift and enabling a readout contrast approaching the maximum value for a critically coupled resonator of $|\Delta S_{11}| = |S_{11}^{\ket{-}} - S_{11}^{\ket{+}}| = 1$ (\figr{fig:DQD_Refl}g).

These results can be understood quantitatively in the context of circuit quantum electrodynamics (cQED) by treating the CQ as a two-level system transversely coupled to the resonator~\cite{Blais_Grimsmo_Girvin_Wallraff_2021}, with coupling strength $g=g_0\tfrac{2t_c}{\Delta E}$, where $g_0 = \alpha e \sqrt{\tfrac{f_r}{8h C_t}}$ is the qubit-resonator coupling and $C_t$ is the total resonator capacitance. 
In the dispersive qubit-cavity limit and neglecting decoherence, a qubit in state $\ket{\pm}$ shifts the resonance by
\begin{equation}
    \delta f_\pm = \pm\frac{2g^2\,\Delta E/h}{(\Delta E/h)^2-f_r^2}
    \label{eq:disp_shift}
\end{equation}
to lowest order (dashed lines in \figr{fig:DQD_Refl})~\cite{Zueco_2009}.
For $f_r\ll\Delta E/h$, \eqr{eq:disp_shift} reduces to $\delta f_\pm=\pm(f_r/2)\,C_{\rm q}/C_t$, i.e., the frequency pull of the quantum capacitance in parallel with the RLC resonator~\cite{Peri_2023}, whereas for $f_r\approx\Delta E/h$ it recovers the dispersive shift of cQED $\chi=g^2/(\Delta E/h-f_r)$~\cite{Blais_Grimsmo_Girvin_Wallraff_2021}.
Notably, both limits are captured by the CQ compact model.
In \figr{fig:DQD_Simple} we have discussed how the CQ in a long-lived excited state presents a negative conductance. Figure~\ref{fig:DQD_Refl} presents the S-parameter from a network-level small-signal analysis with the same frozen-state operating point discussed above. As such, near the resonance condition $\Delta E \approx h f_r$, the negative conductance may push $|S_{11}^{\ket{+}}|>1$. While this can provide additional contrast beyond a purely reactive shift ($|\Delta S_{11}| > 1$), this may also cause instability or self-oscillations~\cite{Liu_2015} since, in the small-signal limit, an inverted qubit acts as a gain element for as long as its population inversion persists. However, in this condition the qubit is maximally coupled to the resonator, which enhances its relaxation~\cite{Krantz_2019}.
Specifically, population decay due to stimulated emission is a second-order effect which does not appear in a small-signal analysis~\cite{Krantz_2019,Blais_Grimsmo_Girvin_Wallraff_2021}, while Purcell relaxation due to spontaneous emission would require either an extension of the model's master equation to the frequency domain~\cite{Malekakhlagh_2022}, or the addition of the environment's impedance seen by the qubit within the model~\cite{Houck_2008}.
We believe this to be outside the scope of this work and is left for future studies.

\begin{figure}[tb]
    \centering
    \includegraphics[width=0.9\linewidth]{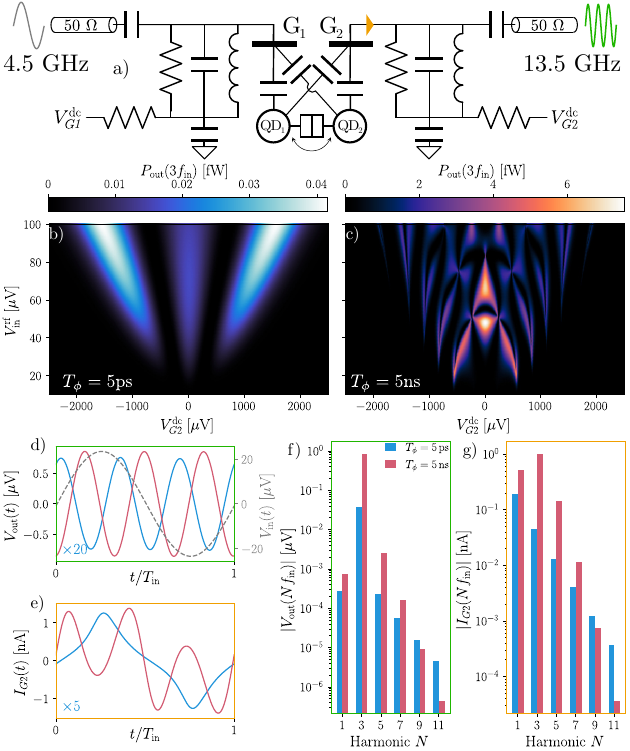}
    \caption{\textbf{Charge-qubit-based frequency tripler.}
    (a) CQ coupled to two RLC resonators acting as band-pass filters for the input and output ($f_{\rm in}=4.5$\,GHz, $f_{\rm out}=13.5$\,GHz, $2t_c=4$\,GHz), and output power at $f_{\rm out}$ simulated via harmonic balance periodic steady state analysis in the incoherent (b) and coherent (c) regimes.
    Periodic steady state of the input and output voltage (d,f) and QD output gate current before filtering by the output RLC band-pass (e,g) in time and frequency domains. The output is shown at $V^{\rm rf}_{\rm in} = 45\,\mu$V and $V_{G2}^{\rm dc} = 0$. Only odd harmonics are shown, since even harmonics are identically zero at zero detuning~\cite{Oakes_Peri_2023}.
    }
    \label{fig:DQD_Mul}
\end{figure}

\textit{\textbf{Charge-qubit-based frequency tripler} --- }Figure~\ref{fig:DQD_Mul} provides an example of how the inherent nonlinearity of the CQ may be exploited. We maintain the same input resonator as in \figr{fig:DQD_Refl}e--g, while the other gate of the CQ is now connected to a second RLC, resonant at three times the input RLC resonant frequency, operating the circuit as a frequency tripler ($f_{\rm in}=4.5$\,GHz, $f_{\rm out}=13.5$\,GHz).
The periodic steady state of the circuit is analyzed via a large-signal harmonic balance analysis, and \figr{fig:DQD_Mul}b,c show the simulated output power at $f_{\rm out}$. 
Figure~\ref{fig:DQD_Mul}b shows the output for an incoherent CQ ($T_\phi \ll h/t_c$), correctly reproducing the three-lobed response as a function of dc detuning measured experimentally~\cite{Oakes_Peri_2023}.
Figure~\ref{fig:DQD_Mul}c simulates the same nonlinear circuit assuming a coherent quantum system ($T_\phi > h/t_c$). Coherence is evidenced by the emergence of coherent Landau-Zener-St{\"u}ckelberg-Majorana interference fringes \cite{vonHorstig_floquet_2024}. It is interesting to note how coherence in the quantum dynamics enhances the nonlinearity of the CQ and provides a significant increase in the output power of the circuit.

To elucidate the device-level mechanism behind the larger output power, \figr{fig:DQD_Mul}d--g analyze the periodic steady state of the circuit at zero detuning.
The CQ's tunnel coupling ($2 t_c = 4$\,GHz) is chosen to be close to, but below, the input frequency. During each cycle, the drive modulates $\varepsilon_{\rm DQD}$, and hence $\Delta E$, which is pushed above $hf_{\rm in}$ whenever $|\varepsilon_{\rm DQD}|>\sqrt{(hf_{\rm in})^2-(2t_c)^2}$. Recalling \figr{fig:DQD_Simple}, the CQ's response at $f_{\rm in}$ then switches from capacitive to inductive within each cycle. This resonantly increased nonlinearity converts the drive into current at $f_{\rm out}$, with the other harmonics suppressed by the output band-pass RLC, providing better harmonic purity at $f_{\rm out}$ (\figr{fig:DQD_Mul}d,f).
In the coherent regime the CQ gate current itself---before filtering by the output filter---contains a larger component at $3f_{\rm in}$ (\figr{fig:DQD_Mul}e,g). Figure~\ref{fig:DQD_Mul}g, in particular, shows the CQ gate current in the frequency domain, highlighting how the third harmonic has a Fourier component larger than the fundamental.
We observe the coherent nonlinearity to be spectrally selective. This may be understood recalling the Floquet theory of an isolated two-level system,~\cite{Peri_2024,vonHorstig_floquet_2024,Ivakhnenko_2023,Shevchenko_2010}. In the fast-passage regime ($f_{\rm in} \gtrsim 2 t_c/h$), the harmonics of the gate current are expected to follow $|{I_{G2}(3f_{\rm in})}/{I_{G2}(f_{\rm in})}| \propto |{J_3(\delta)}/{J_1(\delta)}|$, where $\delta = {\alpha e V^{\rm rf}_{G2}}/{h f_{\rm in}}$ and $J_n$ represent Bessel functions of first kind. The above ratio is larger than unity for $\delta \sim 4$ (corresponding to $V^{\rm rf}_{\rm in} \sim 45\,\mu$V). As such, Floquet engineering of the quantum dynamics may be exploited to suppress the fundamental and optimize frequency power translation. 
The quantum nature of this process is evident when compared with the CQ in the incoherent limit. The short dephasing time causes the CQ to behave semiclassically, and the remaining nonlinearity is provided by the Coulomb blockade---a broadband mechanism which results in a weaker and smoothly decaying harmonic spectrum~\cite{Oakes_Peri_2023}.
This example shows that, when the CQ preserves coherence, its quantum dynamics can dominate the nonlinear response, hence a representative device model must capture its coherent dynamics, not only its semiclassical behavior.

\section{Conclusion and outlook}

This work demonstrates how the modeling framework is able to reproduce coherent phenomena and quantum information manipulation and readout in a manner fully compatible with industry-standard analog circuit simulators. Within standard analyses, the models reproduce the quantum admittance of a CQ and its dependence on the qubit state, coherent Rabi dynamics, and Pauli spin blockade. Furthermore, we have shown the capability to embed such models in larger circuits to perform quantum-classical co-simulations, analyzing dispersive readout of a CQ in agreement with cQED theory, and capturing the coherent enhancement of output power in a CQ-based frequency tripler.
The development of compact models for quantum systems lays the foundations to bridge the gap between coherent quantum phenomena and classical semiconductor technologies, paving the way for a new paradigm in the design of quantum technologies which leverages the many decades of development of electronic computer-aided design and automation tools in the semiconductor industry to reliably simulate and optimize quantum processing units, quantum-classical interfaces, and hybrid quantum-analog circuits.
This provides a practical path for quantum technologies to participate in the design paradigms that have enabled the unprecedented scaling of classical electronics, laying the essential foundations for feasible, very large-scale quantum integration.



\end{document}